\documentclass[11pt]{article}
\usepackage[margin=0.9in]{geometry}
\usepackage[T1]{fontenc}
\usepackage{lmodern}
\usepackage{amsmath,amssymb,amsthm, mathtools}
\usepackage{microtype}
\usepackage{needspace}
\usepackage[colorlinks=true, allcolors=blue]{hyperref}
\usepackage{xcolor}
\usepackage[capitalise,nameinlink]{cleveref}

\newtheorem{theorem}{Theorem}
\newtheorem{lemma}[theorem]{Lemma}

\newtheorem{corollary}[theorem]{Corollary}
\theoremstyle{remark}
\newtheorem{remark}[theorem]{Remark}
\theoremstyle{definition}
\newtheorem{definition}[theorem]{Definition}

\Crefname{lemma}{Lemma}{Lemmas}
\crefname{fact}{Fact}{Facts}
\crefname{theorem}{Theorem}{Theorems}
\crefname{corollary}{Corollary}{Corollaries}
\crefname{claim}{Claim}{Claims}
\crefname{definition}{Definition}{Definitions}
\crefname{subsection}{Subsection}{Subsections}
\crefname{section}{Section}{Sections}
\crefformat{equation}{(#2#1#3)}

\AddToHook{env/lemma/begin}{\crefalias{theorem}{lemma}}
\AddToHook{env/corollary/begin}{\crefalias{theorem}{corollary}}

\newcommand{\F}{\mathbb F_2}
\newcommand{\E}{\mathbb E}
\newcommand{\eps}{\varepsilon}
\newcommand{\Lyr}{\mathcal L}
\newcommand{\W}{\mathcal W}
\newcommand{\T}{\mathcal T}
\newcommand{\one}{\mathbf 1}
\DeclareMathOperator{\Maj}{Maj}
\DeclareMathOperator{\corr}{corr}

\title{Tight correlation bound for Majority}
\author{
Farzan Byramji
\thanks{UC San Diego. Email: {\tt fbyramji@ucsd.edu}. Supported by a Simons Investigator Award \#929894, and NSF awards CCF-2425349 and AF: Medium 2212136.}
\and
Yogesh Dahiya 
\thanks{UC San Diego. Email: {\tt ydahiya@ucsd.edu}. Supported by Simons Investigator Award \#929894.} 
\and 
Shachar Lovett 
\thanks{UC San Diego. Email: {\tt slovett@ucsd.edu}. Supported by Simons Investigator Award \#929894 and NSF award CCF-2425349.} 
}

\begin{document}

\maketitle

\begin{abstract}
We resolve a conjecture of Viola (ICALP 2021) on the correlation between Majority and low-degree polynomials over $\mathbb F_2$. We show that for every $d$, there is an explicit input distribution under which Majority on $n$ bits has correlation at most $6d^2/n$ with every degree-$d$ polynomial. For even $n$, this is the uniform distribution on the two Hamming layers of weights $(n-g)/2$ and $(n+g)/2$, where $g$ is the smallest power of two greater than $d$, as proposed by Viola. This matches, up to constant factors, Viola's distribution-independent lower bound of $\Omega(d^2/n)$ and establishes the optimal correlation bound for Majority.
\end{abstract}

\section{Introduction}

\label{sec:intro}

Understanding the correlation between Boolean functions and
low-degree polynomials over $\mathbb F_2$ is a central problem
in complexity theory. For Boolean functions $f,g:\{0,1\}^n\to\{0,1\}$ and a
distribution $\mu$ on $\{0,1\}^n$, define their correlation 
\[
\corr_\mu(f,g)
\coloneqq \left|\E_{x\sim\mu}[(-1)^{f(x)+g(x)}]\right|
=\left|2\Pr_{x\sim\mu}[f(x)=g(x)]-1\right|.
\]

A classical result of Smolensky \cite{Smo93} shows that every degree-$d$ polynomial has correlation at most $O(d/\sqrt n)$ with the Majority function on $n$ bits under the uniform distribution on $\{0,1\}^n$. This bound is tight up to constants \cite{Vio09}. More generally, Smolensky showed that any polynomial having correlation at least $1 - \eps$ for $2^{-n} \leq \eps \leq 1/3$ under the uniform distribution must have degree $\Omega(\sqrt{n\log(1/\eps)})$.

It is natural to wonder whether a different distribution gives a larger degree lower bound to attain the same correlation compared to the uniform distribution. The notion of probabilistic polynomials is useful for describing upper bounds on degree for arbitrary distributions. An $\eps$-error \emph{probabilistic polynomial} $\mathcal{P}$ for a function $f:\{0,1\}^n \to \{0,1\}$ is a distribution over polynomials $P \in \F[x_1, \dots, x_n]$ such that for every input $x \in \{0,1\}^n$, $\Pr_{P \sim \mathcal{P}}[P(x) = f(x)] \geq 1- \eps$. The degree of a probabilistic polynomial $\mathcal{P}$ is the maximum degree of a polynomial $P$ in the support of $\mathcal{P}$.
Alman and Williams~\cite{AW15} constructed an $\eps$-error probabilistic polynomial of degree $O(\sqrt{n\log(1/\eps)})$ for Majority. By averaging, under every input distribution, some polynomial of this degree has correlation at least $1-2\eps$ with Majority. Consequently, for degrees $d=\Omega(\sqrt n)$, Smolensky's bound cannot be improved even if we consider a different distribution. 

For $d=o(\sqrt n)$, however, it remained open whether a different input distribution could give a substantially
smaller correlation bound than $O(d/\sqrt n)$. Viola~\cite{Vio21} constructed a probabilistic polynomial of degree $d$ that agrees with Majority on every input with probability at least $1/2+\Omega(d^2/n)$. Thus, under every input distribution, some degree-$d$
polynomial has correlation $\Omega(d^2/n)$ with Majority. Viola conjectured that this bound is optimal and proposed a uniform distribution over layers of
weights $n/2\pm2^{\ell-1}$, with $d<2^\ell \leq 2d$ as a candidate for witnessing the matching upper bound. We prove this conjecture, using precisely the proposed distribution. Let
\[
\Lyr_w^{(n)}
:=\{x\in\{0,1\}^n:|x|=w\},
\qquad
\Maj_n(x):=\one[|x|>n/2].
\]

\begin{theorem}\label{thm:main}
Let $n$ be even and $1\le d\le n/4$, and let $g$ be
the smallest power of two strictly greater than $d$.
Set $k=(n-g)/2$, and let $\mu$ be the uniform distribution on
\(
\Lyr_k^{(n)}\cup\Lyr_{k+g}^{(n)}.
\)
Then every polynomial $P\in\mathbb F_2[x_1,\ldots,x_n]$ 
of degree at most $d$ satisfies
\[
\corr_\mu(P,\Maj_n)
\le 1-\frac{\binom{n}{k-d}}{\binom{n}{k}}
\le \frac{6d^2}{n}.
\]
\end{theorem}

In other words, every degree-$d$ polynomial agrees with
Majority on at most a $1/2+3d^2/n$ fraction of inputs
under $\mu$. Together with Viola's lower bound, this
establishes the optimal worst-case correlation with
Majority, up to constant factors. The same bound
holds for odd $n$ after shifting the two layers.

\paragraph{AI methodology.}
The proof of \Cref{thm:main} was essentially discovered by GPT-6 Astra. The authors extracted the key ideas from the AI-generated proof and
reformulated the argument in terms of certifying polynomials, resulting in the present proof, which they found more natural and intuitive.
The exposition and writing are by the authors, with AI tools used to assist with copyediting and typesetting.

\paragraph{Notation.}
Write $[n]=\{1,\ldots,n\}$. A $j$-set is a set
of cardinality $j$. For $x\in\{0,1\}^n$, write
$|x|=\sum_{i=1}^n x_i$ for its Hamming weight.
Recall that
\(
\Lyr_w^{(n)}:=\{x\in\{0,1\}^n:|x|=w\}
\)
denotes the Hamming cube slices for each integer $0\le w\le n$.
For $S\subseteq[n]$, let $x_S=(x_i)_{i\in S}$
denote the corresponding subvector and
$x^S=\prod_{i\in S}x_i$ the corresponding monomial,
with $x^\varnothing=1$.
We write $1^S\in\{0,1\}^n$ for the indicator vector
of $S$ and $1^m$ for the all-ones vector of length $m$.

Throughout, polynomials are over $\mathbb F_2$
and are multilinear unless otherwise stated;
products are multilinearized when necessary.
We use lowercase letters such as $f,h$ for functions
and uppercase letters such as $P,Q,R$ for polynomials.
For $\Omega\subseteq\{0,1\}^n$, write $P|_\Omega$
for the restriction of $P$ to $\Omega$.
A polynomial $P$ represents a function
$f:\Omega\to\mathbb F_2$ if $P(x)=f(x)$ for every
$x\in\Omega$. The degree of $f$ is the minimum
degree of a polynomial representing it. We write
\(
\deg_w(P):=\deg\bigl(P|_{\Lyr_w^{(n)}}\bigr)
\)
for the minimum degree of a polynomial which agrees with $P$ on inputs of weight $w$.

\paragraph{Organization.}
\cref{sec:overview} presents the main ideas
of the proof. \cref{sec:ballot} describes ballot monomials and their properties required for our proof, and \cref{sec:proof}
proves \cref{thm:main}.

\section{Proof overview}\label{sec:overview}

Let $g$ be the smallest power of two greater than $d$,
set $k=(n-g)/2$, and write
\(
\Omega=\Lyr_k^{(n)}\cup\Lyr_{k+g}^{(n)}.
\)
Let $h$ be the restriction of $\Maj_n$ to $\Omega$,
so that $h$ is $0$ on the lower layer and $1$ on
the upper layer. Our goal is to show that every
degree-$d$ polynomial makes at least
$\binom{n}{k-d}$ errors on $\Omega$.

\paragraph{Certificate degree bounds.}
We begin with a simpler question: what degree is
needed for a one-sided approximation to $h$?
Specifically, we seek a polynomial $R$ that vanishes
on $h^{-1}(0) = \Lyr_k^{(n)}$ and is nonzero somewhere on $h^{-1}(1) = \Lyr_{k+g}^{(n)}$. Such a polynomial is called a
\emph{1-certifying polynomial} for $h$~\cite{KS18}.

An elementary consequence of Lucas's theorem~\cite{Lucas1878} shows
that, when $g\le k$, every such polynomial has degree
at least $g$. Indeed, a polynomial of degree less
than $g$ that vanishes on $\Lyr_k^{(n)}$ must also
vanish on $\Lyr_{k+g}^{(n)}$.
We prove this propagation property in
\cref{lem:arithmetic}.
The bound is tight: the degree-$g$ elementary
symmetric polynomial, with a suitable constant
added, is $0$ on the lower layer and $1$ on the
upper layer.

The basic bound accounts only for separating the
layers. We prove a stronger bound that also accounts
for the behavior of the certificate on the upper
layer: every certifying polynomial $R$ of degree
at most $k$ satisfies
\[
\deg R\ge g+\deg_{k+g}(R).
\]
Thus, separating the layers costs at least degree $g$, in addition to the degree needed to
represent the upper-layer restriction.

\paragraph{From approximators to certificates.}
We now use these certificate bounds to prove the
mistake bound. Suppose, toward a contradiction,
that a polynomial $P$ of degree at most $d$ makes
fewer than $\binom{n}{k-d}$ errors on $\Omega$.
We seek to convert $P$ into a certifying polynomial
by multiplying it by an \emph{error-locator polynomial}
$Q$ that vanishes wherever $P$ disagrees with $h$.
Then
\[
PQ=hQ\qquad\text{on }\Omega.
\]
Thus $PQ$ vanishes on $\Lyr_k^{(n)}$ and agrees
with $Q$ on $\Lyr_{k+g}^{(n)}$. If $Q$ is nonzero
somewhere on the upper layer, $PQ$ is a certifying
polynomial.

Multiplication by $Q$ increases the degree, so the
basic bound $\deg(PQ)\ge g$ need not contradict
$\deg P<g$. We therefore require more than
nonvanishing on the upper layer: we choose $Q$
whose degree is preserved on the upper layer.
Since $PQ$ agrees with $Q$ on that layer, the
stronger certificate bound then includes the full
degree of $Q$. Provided that $\deg(PQ)\le k$,
we obtain
\[
\deg P+\deg Q
\ge\deg(PQ)
\ge g+\deg_{k+g}(PQ)
=g+\deg_{k+g}(Q)
=g+\deg Q,
\]
contradicting $\deg P\le d<g$.

Thus, to rule out $P$, it suffices to find a nonzero
error locator $Q$ of degree at most $k-d$ whose
degree is preserved on the upper layer.
The degree bound ensures $\deg(PQ)\le k$, while
degree preservation ensures that $PQ$ is a
certificate and allows $\deg Q$ to cancel in the
comparison above. It remains to construct such
a $Q$ using the assumption that $P$ makes too
few errors.

\paragraph{Choosing the error locator.}
We construct $Q$ by dimension counting.
Requiring $Q$ to vanish at each error imposes
one homogeneous linear constraint per error.
We therefore seek a linear space $V$ of multilinear
polynomials of degree at most $k-d$ such that
\[
\dim V=\binom{n}{k-d},
\qquad
\deg_{k+g}(Q)=\deg Q
\quad\text{for every nonzero }Q\in V.
\]
By our assumption on the number of errors, there
are fewer constraints than the dimension of $V$.
Hence there is a nonzero $Q\in V$ vanishing at
every error. This polynomial has all the required
properties and yields the desired contradiction.

A space with these properties comes from ballot
monomials, which arise naturally in the study of
polynomial functions on Hamming
layers~\cite{HegedusRonyai2003}.
For $t\le\min\{w,n-w\}$, the ballot monomials of
degree at most $t$ form a basis for the functions
of degree at most $t$ on $\Lyr_w^{(n)}$.
There are $\binom{n}{t}$ such monomials, and their
span preserves degree under restriction to that
layer. Taking $t=k-d$ and $w=k+g$ gives the
required space $V$.

We define ballot monomials in
\cref{sec:ballot} and, for completeness,
prove the properties we need.
We also use ballot representations to prove the
stronger certificate bound, whose statement
applies to arbitrary certifying polynomials.

\section{Ballot monomials}
\label{sec:ballot}

We recall ballot monomials and their basis and
degree-preservation properties on Hamming
layers~\cite{HegedusRonyai2003}.
For completeness, we give self-contained proofs
using swap derivatives, which we will also use
to prove the stronger certificate bound.

\begin{definition}[Ballot monomials]
Let $S=\{s_1,\ldots,s_j\}\subseteq[n]$, where
$s_1<\cdots<s_j$. We call $S$ \emph{ballot} if
$s_i\ge 2i$ for every $i\in[j]$, and call the
corresponding monomial $x^S$ a \emph{ballot monomial}.
For $0\le t\le n/2$, define
\[
\W_t^{(n)}
:=\operatorname{span}_{\mathbb F_2}
\{x^S:S\subseteq[n]\text{ is ballot},\ |S|\le t\}.
\]
\end{definition}

We first count ballot monomials and establish a
pairing property that will be useful when studying
their restrictions to Hamming layers.

\begin{lemma}[Ballot count]\label{lem:ballot}
For $0\le j\le n/2$, the number of ballot
$j$-subsets in $[n]$ is
\[
\binom {n}{j}-\binom{n}{j-1},
\]
where $\binom {n}{-1}=0$. Consequently,
\(\dim\W_t^{(n)}=\binom{n}{t}.\) Moreover, a set $S=\{s_1,\ldots,s_j\}\subseteq[n]$,
with $s_1<\cdots<s_j$, is ballot if and only if
there exist distinct $b_1,\ldots,b_j\in[n]\setminus S$
such that $b_i<s_i$ for every $i\in[j]$.
\end{lemma}

\begin{proof}
We first prove the counting formula by a standard
reflection argument. Identify each subset of $[n]$
with its $0/1$ indicator string. A set is ballot precisely
when every prefix contains at least as many zeros
as ones. For a non-ballot $j$-set, flip the bits in the
shortest prefix containing more ones than zeros (by minimality, the difference is precisely 1).
This produces a $(j-1)$-set. Conversely, given
any $(j-1)$-set, flip the shortest prefix containing
more zeros than ones (again, by minimality the difference must be 1). Such a prefix exists since $j\leq n/2$
and therefore the entire string contains at least two more zeros
than ones. These operations are inverse to each
other, giving a bijection between non-ballot
$j$-sets and $(j-1)$-sets. The counting formula
follows, and summing over $j\le t$ gives $\dim\W_t^{(n)}=\binom{n}{t}$.

For the pairing property, suppose $S$ is ballot.
We choose the partners $b_i<s_i$ greedily.
Among the $s_i-1$ positions preceding $s_i$,
exactly $i-1$ belong to $S$, and another $i-1$
have already been chosen as partners for the first
$i-1$ elements of $S$. Thus
\(
s_i-2i+1\ge1
\)
positions remain available for $b_i$. Conversely, if such partners exist, the first
$i$ elements of $S$ and their $i$ distinct
partners all lie in $[s_i]$. Hence $s_i\ge2i$,
so $S$ is ballot.
\end{proof}

\paragraph{Swap derivatives.}
An ordinary discrete derivative compares two inputs
differing in one coordinate, which changes their
Hamming weight. To study functions on a Hamming
layer, we instead compare inputs obtained by
exchanging a $0$ and a $1$. This uses only values
within the same layer.

\begin{definition}[Swap derivatives]
For distinct $i,j\in[n]$, write $y=x_{[n]\setminus\{i,j\}}$. The \emph{swap derivative} of a polynomial $A$ with respect to $\{x_i, x_j\}$ is the polynomial on the remaining
coordinates defined by
\[
\Delta_{i, j}A (y) = A(x_i = 0, x_j = 1, y) + A(x_i = 1, x_j = 0, y).
\]
\end{definition}

On an input $y$ of weight $w-1$, the swap derivative
uses only values of $A$ on $\Lyr_w^{(n)}$.
Thus, for $1\le w\le n-1$, it also induces a linear
operator from functions on $\Lyr_w^{(n)}$ to
functions on $\Lyr_{w-1}^{(n-2)}$. Like ordinary discrete derivatives, swap derivatives
lower degree. To see this, write
\[
A=A_{00}+x_iA_{10}+x_jA_{01}+x_ix_jA_{11},
\]
where the four polynomials $A_{ab}$ involve neither
$x_i$ nor $x_j$. Then
\[
\Delta_{i,j}A
=(A_{00}+A_{01})+(A_{00}+A_{10})
=A_{01}+A_{10},
\]
since the two copies of $A_{00}$ cancel over
$\mathbb F_2$. Consequently, if $\deg A\ge1$,
\begin{equation}\label{eq:degree-drop-1}
\deg(\Delta_{i,j}A)\le\deg A-1.
\end{equation}

Ordinary discrete derivatives can extract the coefficient of a monomial of maximum degree. The following lemma gives an analogous property
for ballot polynomials. It shows that for every nonzero ballot polynomial, there is a suitable sequence of swap derivatives which results in $1$ when applied to that ballot polynomial. We will use this to prove that ballot monomials of degree at most $k$ remain linearly independent
when restricted to either $\Lyr_k^{(n)}$ or $\Lyr_{n-k}^{(n)}$, and that their span preserves degree under these restrictions.

\begin{lemma}[Paired extraction]\label{lem:extraction}
Let $0\ne Q\in\W_t^{(n)}$ and $j=\deg Q$.
There exist $j$ disjoint pairs $(a_i,b_i)$
of coordinates in $[n]$ such that
\[
\Delta_{a_1,b_1}\cdots\Delta_{a_j,b_j}Q=1.
\]
\end{lemma}
\begin{proof}
If $j=0$, then $Q=1$, and the conclusion is
immediate. Assume $j\ge1$. Among the degree-$j$
monomials occurring in $Q$, choose $x^S$
minimizing $\sum_{s\in S}s$.
Write $S=\{a_1,\ldots,a_j\}$, with
$a_1<\cdots<a_j$.
Since $S$ is ballot, \cref{lem:ballot}
provides distinct partners $b_i<a_i$ outside $S$.

For brevity, let $\T Q = \Delta_{a_1, b_1}\Delta_{a_2, b_2}\dots \Delta_{a_j, b_j} Q$. A monomial of degree at most $j$ contributes
to $\T Q$ only if it contains exactly one
endpoint of each pair and no unpaired
coordinate. The monomial $x^S$ satisfies
this condition and contributes $1$.

Any other monomial satisfying this condition
is obtained from $x^S$ by replacing at least
one $a_i$ with its smaller partner $b_i$.
Its index sum is therefore strictly smaller
than that of $S$, so it cannot occur in $Q$
by our choice of $S$. Thus $x^S$ is the unique contributing monomial,
and $\T Q=1$.
\end{proof}

\paragraph{Bases on Hamming layers.}
We now establish the basis properties of ballot
monomials.

\begin{theorem}[Ballot bases~\cite{HegedusRonyai2003}]
\label{thm:ballot-basis}
Let $0\le k\le n/2$ and $w\in\{k,n-k\}$.
\begin{enumerate}
    \item Every function $f:\Lyr_w^{(n)}\to\mathbb F_2$
    has a unique representative in $\W_k^{(n)}$.
    \item For $0\le d\le k$, every function on
    $\Lyr_w^{(n)}$ of degree at most $d$ has a
    unique representative in $\W_d^{(n)}$.
\end{enumerate}
Equivalently, the restrictions of ballot monomials
of degree at most $k$ form a basis for all functions
on either layer, and those of degree at most $d$
form a basis for the functions of degree at most $d$.
\end{theorem}

\begin{proof}
Let $0\ne Q\in\W_k^{(n)}$ and set $r=\deg Q$.
By \cref{lem:extraction}, there is an operator
$\T$ consisting of $r$ disjoint swap derivatives
such that $\T Q=1$.
Since $r\le k=\min\{w,n-w\}$, we can choose an
assignment $z$ to the remaining $n-2r$ coordinates
of weight $w-r$.
Every input used to evaluate $\T Q(z)$ has weight
$w$. Hence $Q$ cannot vanish on $\Lyr_w^{(n)}$,
as this would imply $\T Q(z)=0$.

Restriction to $\Lyr_w^{(n)}$ is therefore injective
on $\W_k^{(n)}$.
By \cref{lem:ballot}, $\W_k^{(n)}$ has dimension
$\binom{n}{k}$, as does the space of all
$\mathbb F_2$-valued functions on $\Lyr_w^{(n)}$.
Thus restriction is bijective, proving the first part.

For the second part, let $f$ have degree at most $d$,
and let $Q\in\W_k^{(n)}$ be its unique representative.
Suppose $r=\deg Q>d$, and choose $\T$ and $z$ as above.
Let $P$ be a polynomial of degree at most $d$
representing $f$. Since $P$ and $Q$ agree on the layer,
$\T P(z)=\T Q(z)=1.$ But $r>d$ swap derivatives annihilate $P$,
a contradiction. Hence $Q\in\W_d^{(n)}$,
and uniqueness follows from the first part.
\end{proof}

The degree-preservation property needed in our
argument follows immediately.

\begin{corollary}[Degree preservation]
\label{cor:degree-preservation}
Let $0\le t\le\min\{w,n-w\}$ and $Q\in\W_t^{(n)}$.
Then
\(
\deg_w(Q)=\deg Q.
\)
\end{corollary}
\begin{proof}
The claim is immediate for $Q=0$.
Otherwise, if the restriction had degree
$\deg_w(Q) = s<\deg Q$, \cref{thm:ballot-basis}
would give a representative in $\W_s^{(n)}$.
This would contradict uniqueness of the ballot
representation.
\end{proof}

\section{Proof of \cref{thm:main}}
\label{sec:proof}

We first establish degree lower bounds for certifying
polynomials on two Hamming layers. We then use
error-locator polynomials to derive the mistake
bound and conclude the proof of the main theorem.

\subsection{Certificate degree bounds}

\begin{definition}[1-certifying polynomial]
Let $\Omega\subseteq\{0,1\}^n$ and let
$h:\Omega\to\mathbb F_2$ be a nonzero function.
A polynomial $R$ is \emph{1-certifying} for $h$
if it vanishes on $h^{-1}(0)$ and is nonzero
at some point of $h^{-1}(1)$.
\end{definition}

We consider functions that are $0$ on a lower
Hamming layer and $1$ on an upper Hamming layer.
A 1-certifying polynomial for such a function
vanishes on the lower layer and is nonzero
somewhere on the upper layer.
We refer to these simply as certifying polynomials.

We begin with a layer-propagation lemma: a polynomial
of sufficiently low degree that vanishes on one
Hamming layer must also vanish on another suitably
separated layer. This will yield the basic certificate
degree bound. The lemma is a special case of Heged\H{u}s's
lemma~\cite{Heg10}, in the form presented
in~\cite[Lemma 1.1]{Sri23}. We give a short proof
using Lucas's theorem~\cite{Lucas1878}.

\begin{lemma}[Layer propagation]\label{lem:arithmetic}
Let $g$ be a power of two and let
$0\le d\le k\le n-g$ be integers.
If $d<g$, then every polynomial $P$ of degree
at most $d$ satisfies
\[
P\equiv0 \text{ on }\Lyr_k^{(n)}
\quad\Longrightarrow\quad
P\equiv0 \text{ on }\Lyr_{k+g}^{(n)}.
\]
\end{lemma}
\begin{proof}
Lucas's theorem~\cite{Lucas1878} gives
\begin{equation}\label{eq:binomial-parity}
\binom{g+b}{b}\equiv1\pmod2
\qquad (0\le b<g).
\end{equation}
We first use this to show that every polynomial $Q$  of degree at most
$d$ on $d+g$ variables satisfies 
\begin{equation}\label{eq:top-identity}
Q(1^{d+g})
=\sum_{\substack{u\in\{0,1\}^{d+g}\\|u|=d}}Q(u).
\end{equation}
By linearity, it suffices to check this for a monomial $x^S$ of degree $s\le d$.
Its value at $1^{d+g}$ is $1$.
On the weight-$d$ layer, it is $1$ precisely when
all coordinates in $S$ are $1$. There are $\binom{d+g-s}{d-s}$ such inputs. By \eqref{eq:binomial-parity}, this number is odd,
proving \eqref{eq:top-identity}.

Now suppose $P$ vanishes on $\Lyr_k^{(n)}$.
Fix any $T\subseteq[n]$ of size $k+g$, and choose
$A\subseteq T$ of size $k-d$.
Set the coordinates in $A$ to $1$ and those
outside $T$ to $0$. The resulting polynomial $Q$
has degree at most $d$ on the $d+g$ coordinates
in $T\setminus A$.

Every weight-$d$ input to $Q$ corresponds to a
weight-$k$ input to $P$, so $Q$ vanishes on the
weight-$d$ layer. Applying \eqref{eq:top-identity}
therefore gives
\[
P(1^T)=Q(1^{d+g})=\sum_{|u|=d}Q(u)=0.
\]
Since $T$ was arbitrary, $P$ vanishes on
$\Lyr_{k+g}^{(n)}$.
\end{proof}

When $g\le k$, this immediately implies that every
certifying polynomial has degree at least $g$:
a polynomial of smaller degree that vanishes on
the lower layer must also vanish on the upper layer.
The bound is tight. The degree-$g$ elementary
symmetric polynomial
\[e_g(x)=\sum_{\substack{S\subseteq[n]\\|S|=g}}x^S,\]
takes the value $\binom{w}{g}\bmod2$ on
$\Lyr_w^{(n)}$, and Lucas's theorem gives
\[
\binom{k+g}{g}+\binom{k}{g}\equiv1\pmod2.
\]
Thus, after adding a suitable constant, $e_g$
is $0$ on the lower layer and $1$ on the upper layer, forming a certifying polynomial.

We next strengthen this certificate bound by
accounting for the degree needed to represent
the certificate's restriction to the upper layer.

\begin{theorem}[Certificate degree bound]
\label{thm:certificate}
Let $n=2k+g$, where $k$ is a nonnegative integer
and $g$ is a power of two.
Every polynomial $R$ of degree at most $k$
that vanishes on $\Lyr_k^{(n)}$ and is nonzero
somewhere on $\Lyr_{k+g}^{(n)}$ satisfies
\[
\deg R\ge g+\deg_{k+g}(R).
\]
\end{theorem}

\begin{proof}
By \cref{thm:ballot-basis}, the restriction
of $R$ to $\Lyr_{k+g}^{(n)}$ has a unique
representative $Q\in\W_k^{(n)}$.
Since this restriction is nonzero, $Q\ne0$.
By \cref{cor:degree-preservation},
\[
r:=\deg Q=\deg_{k+g}(R)\le\deg R\le k.
\]

\cref{lem:extraction} gives an operator $\T$
consisting of $r$ disjoint swap derivatives
such that $\T Q=1$.
Set $A=\T R$, a polynomial on $n-2r$ variables.
Since each swap derivative lowers degree,
\[
\deg A\le\deg R-r\le k-r.
\]

For an input $z$ to $A$, every input to $R$
used in evaluating $A(z)$ has weight $|z|+r$:
each of the $r$ coordinate pairs contributes
exactly one $1$.
Consequently, if $|z|=k-r$, all these inputs
lie on $\Lyr_k^{(n)}$, where $R$ vanishes.
If $|z|=k+g-r$, they lie on
$\Lyr_{k+g}^{(n)}$, where $R$ agrees with $Q$,
so $A(z)=\T Q(z)=1$.
Thus
\[
A\equiv0 \text{ on }\Lyr_{k-r}^{(n-2r)},
\qquad
A\equiv1 \text{ on }\Lyr_{k+g-r}^{(n-2r)}.
\]

If $\deg R-r<g$, \cref{lem:arithmetic},
applied with degree bound $\deg R-r\le k-r$,
would force $A$ to vanish on the upper layer
as well. This is a contradiction, so
$\deg R\ge g+r$, as required.
\end{proof}

\subsection{From certificates to a mistake bound}

We now use the certificate degree bound to prove
a mistake bound for any power-of-two gap $g>d$.
The main theorem follows by choosing $g$ to be
the smallest power of two greater than $d$.

\begin{theorem}[Two-layer mistake bound]
\label{thm:general}
Let $n=2k+g$, where $k$ is a positive integer
and $g$ is a power of two. Suppose $1\le d\le k$ and $d<g$. Let $\mu$ be uniform on
\(
\Omega=\Lyr_k^{(n)}\cup\Lyr_{k+g}^{(n)},
\)
and let $h:\Omega\to\mathbb F_2$ be $0$ on the
lower layer and $1$ on the upper layer. Every polynomial $P$ of degree at most $d$
makes at least $\binom{n}{k-d}$ errors on $\Omega$.
Consequently,
\[
\corr_\mu(P,h)
\le 1-\frac{\binom{n}{k-d}}{\binom{n}{k}}
\le \frac{2d(g+d)}{n}.
\]
\end{theorem}

\begin{proof}
Let
\(
D=\{x\in\Omega:P(x)\ne h(x)\}
\)
be the error set of $P$, and set $t=k-d$.
We first show that $|D|\ge\binom{n}{t}$.
Suppose otherwise. Since $\dim\W_t^{(n)}=\binom{n}{t}$ by
\cref{lem:ballot},  there exists a nonzero
$Q\in\W_t^{(n)}$ vanishing on $D$. Therefore, by construction,
$PQ=hQ$ on $\Omega$.
Thus $PQ$ vanishes on the lower layer and agrees
with $Q$ on the upper layer.
\cref{cor:degree-preservation} ensures
that $Q$ remains nonzero on the upper layer and
retains its degree there. Hence $PQ$ is a
certifying polynomial. Moreover,
$\deg(PQ)\le d+t=k$, so
\cref{thm:certificate} gives
\[
\deg P+\deg Q
\ge\deg(PQ)
\ge g+\deg_{k+g}(PQ)
=g+\deg_{k+g}(Q)
=g+\deg Q.
\]
This contradicts $\deg P\le d<g$, proving
\begin{equation}\label{eq:mistake-count}
|D|\ge\binom{n}{k-d}.
\end{equation}
It remains to translate this mistake bound
into a correlation bound. Write
$B=\binom {n}{k}$ and $M=\binom {n}{k-d}$.
Both layers $\Lyr_{k}^{(n)}$ and $\Lyr_{k+g}^{(n)}$ have size $B$. Applying
\eqref{eq:mistake-count} to $P$ and $P+1$
shows that
\[
M\le |D|\le 2B-M,
\]
since the error sets of $P$ and $P+1$
partition $\Omega$. Therefore,

\[
\corr_\mu(P,h)
=\left|1-\frac{|D|}{B}\right|
\le 1-\frac MB.
\]

Finally, using $n-2k=g$, we have
\begin{align*}
\frac{M}{B} = \frac{\binom n{k-d}}{\binom nk}
&=\prod_{i=0}^{d-1}
  \frac{k-(d-1)+i}{n-k+i+1}
=\prod_{i=0}^{d-1}
  \left(1-\frac{g+d}{n-k+i+1}\right).
\end{align*}
The inequality
$1-\prod_i(1-u_i)\le\sum_i u_i$
gives
\begin{align*}
1-\frac{M}{B} = 1-\frac{\binom n{k-d}}{\binom nk}
&\le\sum_{i=0}^{d-1}
  \frac{g+d}{n-k+i+1}\le\frac{d(g+d)}{n-k+1}\le\frac{2d(g+d)}n.
\end{align*}
This completes the proof.
\end{proof}

\begin{remark}
    \cref{thm:general} can be generalized to gaps $g$ which are not powers of $2$. The condition $d < g$ in the statement is now changed to require that $d$ is smaller than the greatest power of $2$ dividing $g$. It is not hard to verify that the above proof can be modified to prove this more general statement.
\end{remark}

\begin{proof}[Proof of \cref{thm:main}]
Let $g$ be the smallest power of two greater
than $d$, and set $k=(n-g)/2$.
Then $d<g\le2d$. Since $d\le n/4$, $d\leq k$. Thus \cref{thm:general} applies. As $h$ agrees with $\Maj_n$ on the two layers,
\[
\corr_\mu(P,\Maj_n)
\le1-\frac{\binom{n}{k-d}}{\binom{n}{k}}
\le\frac{2d(g+d)}n
\le\frac{6d^2}n.
\qedhere
\]
\end{proof}

\bibliographystyle{alpha}
\bibliography{BoolFnrefs}
\end{document}